\documentclass[pdflatex,sn-nature]{sn-jnl}
\usepackage{amsmath,amssymb,graphicx}
\usepackage{manyfoot}
\usepackage{xcolor}
\usepackage{array}
\setcitestyle{super,open={},close={}}

\begin{document}

\title[Qusager]{Qusager, An Agentic Workflow For Coupled Heat And Charge Transport}

\author*[1]{\fnm{Mohamed} \sur{Nawwar}}\email{mnawwar@ucsb.edu}
\author[2]{\fnm{Dibyata} \sur{Rout}}
\author[2]{\fnm{Stephen D.} \sur{Wilson}}
\author*[1]{\fnm{Bolin} \sur{Liao}}\email{bliao@ucsb.edu}
\affil[1]{\orgdiv{Department of Mechanical Engineering}, \orgname{University of California, Santa Barbara}, \orgaddress{\city{Santa Barbara}, \state{CA}, \country{USA}}}
\affil[2]{\orgdiv{Materials Department}, \orgname{University of California, Santa Barbara}, \orgaddress{\city{Santa Barbara}, \state{CA}, \country{USA}}}

\abstract{AI agents are beginning to run transport experiments and interpret their results. Yet the conclusions drawn by language models can vary between runs and are difficult to reconstruct. These experiments have also measured mostly electrical properties, which often cannot distinguish mechanisms that produce similar resistivity. Distinguishing them requires the thermal and thermoelectric response interpreted through one physical model that accounts for every measured coefficient. Here we present Qusager, a workflow for coupled heat and charge transport in which AI agents coordinate first-principles calculations, literature mining, experimental measurements and analysis, while deterministic code fits the data and classifies each candidate mechanism by a fixed rule. We applied Qusager to CeCd$_3$P$_3$, a layered compound with conflicting reports of its transport. The workflow placed the crystal near the metal--insulator threshold and provisionally supported ionized-impurity and polar-optical scattering. It left a field-induced drop in the thermal conductivity unexplained, rather than forcing it onto a magnetic mechanism, and proposed an experiment to identify its origin. In a blinded benchmark of 17 synthetic transport cases, language models working alone, taken together, made false claims of support in every type of case, whereas Qusager made them only when the underlying physics lay outside its candidate models. Across repeated analyses, Qusager reproduced 93\% of its classifications, compared with 54--66\% for the two standalone language models tested. These results show how physical constraints and predefined criteria can reduce false claims and improve the reproducibility of AI-assisted experimental inference.}

\maketitle

AI agents increasingly plan and conduct experiments in materials science. Robotic platforms synthesize and characterize inorganic materials\cite{Szymanski2023}, language-model agents design and run chemical reactions\cite{Boiko2023,Bran2024}, and multi-agent systems propose and test hypotheses\cite{Ghareeb2026,Gottweis2026,Wu2026}. In physics, machine learning has been used to tune quantum devices\cite{Moon2020} and to guide scanning-probe, neutron, beamline and accelerator experiments\cite{Krull2020,TeixeiraParente2023,Chen2026X,Hellert2026}. Recent studies have extended these approaches to the planning and analysis of transport and microscopy measurements in quantum materials\cite{Rha2026,Gomez2026,Qiu2026,Bauer2026}. In these studies, the agents mainly operate the instrument or interpret data that have already been collected, and theory, when used, enters only after the measurement\cite{Qiu2026}.

Even a well-documented measurement leaves room for choosing which data to retain and which candidate physics mechanisms to include in fitting the data. Independent researchers can reach different conclusions from the same dataset\cite{Silberzahn2018,BotvinikNezer2020,Bertran2026}, and automation can make these choices harder to inspect\cite{Luo2026}. The problem is particularly worse when a large language model (LLM) interprets the data because its judgments can vary across runs and can be difficult to reconstruct. Recent agentic studies have used blinded comparisons with human experts to assess those judgments\cite{Gomez2026,Qiu2026}. In a recent benchmark of end-to-end physics research, no agent configuration passed more than 46 of its 168 attempts, and a failure analysis traced most failures to insufficient rigor and limited expert intuition rather than to missing physics knowledge or execution errors\cite{You2026}. Deciding in advance how the data will be judged and recording each decision, make verdicts reproducible and more reliable\cite{Klein2005,Nosek2018,Wilkinson2016,MacKnight2026,Tang2025}.

Heat and charge transport in a new material is well suited to this approach, for two reasons. First, the competing explanations can be written down before the measurement as quantitative models. First-principles calculations give the electronic bands, phonons and magnons of the specific material before any data are taken, so each physical candidate mechanism enters as a term with its own parameters that predicts the measured coefficients, rather than as a qualitative hypothesis formed after seeing the data. Second, joint measurements of heat and charge transport constrain these models from several directions. Electrical transport constrains the density, sign and mobility of the carriers; thermoelectric transport is sensitive to how their conduction varies with energy; and thermal transport probes heat carried by electrons, phonons and magnons together. Mechanisms that produce similar resistivity curves can therefore predict different thermoelectric or thermal responses. Measuring these quantities on one crystal gives the models a common sample geometry and defect population, and fitting them together requires one set of parameters to account for all of them. Agentic transport studies have so far measured mainly electrical properties\cite{Rha2026,Gomez2026,Bauer2026}, and so have not used the thermoelectric and thermal channels that separate many of the transport mechanisms. This limits how an autonomous experiment can explain the material it studies, resulting in wrong conclusions. As these experiments become a source of training data sets for AI models in materials science, a wrong conclusion can propagate into later models, where it is hard to detect. Those models in turn guide the next experiments, so an error can reinforce itself rather than being corrected\cite{Wang2026,Shumailov2024}.

In our attempt to resolve these issues, we introduce Qusager, an agentic workflow running on Claude Opus~5.5. The workflow combines first-principles inputs computed before the data, joint measurements of heat and charge transport, and classification of the evidence by deterministic code. AI agents coordinate the study, while deterministic code constructs the models, fits the data and classifies each mechanism, so that the same data and models always yield the same outcome. We describe the workflow in figure 1 and apply it to CeCd$_3$P$_3$ (Figs.~2 and 3). The first cycle identifies plausible scattering mechanisms and turns an unresolved field response into a specific experimental test. A blinded benchmark on synthetic cases with known answers shows that Qusager confines its false claims of support to physics outside its candidate models and reproduces its classifications more consistently than language models working alone (Fig.~4).

\section*{From a material composition to a signed decision}

Qusager operates as an iterative loop that turns a material composition and a transport question into a physical verdict (Fig.~1a). The workflow has two parts, a theory side, carried out once per material and an experimental loop that is repeated until a verdict is reached. At the center of both is PhysCard, our deterministic modeling code, built on a library of 51 mechanisms, each with a fixed physical form and bounded parameters. Of these, 43 are physical transport mechanisms, such as phonon drag and magnon--phonon scattering, and 8 are instrument artifacts, such as radiation loss and heat leakage through the leads. Two further codes are involved in the workflow: TransportLab controls the instrument and its electronics, and TransportAnalysis checks data quality and calculates physical values from the raw data. AI agents, coordinated by Qusager, carry out the work that needs flexibility, such as running first-principles calculations, refining the models with the literature, planning experiments and drafting decisions, and they move the work between the codes, which they use as tools. The agents decide what to run, while the codes compute every number. Through this combination of agents and deterministic code, each physical verdict is reproducible, and its basis can always be checked.

The loop begins with a composition handed by the user to the agent that runs DFT calculations. The DFT agent starts by searching structural databases and literature to identify the structure and lattice parameters of the given compound, and builds the calculation based on its findings. It then assesses the sensitivity of the bands to the Hubbard $U$ and to spin--orbit coupling. Phonons are obtained from machine-learned interatomic potentials (MLIPs), which give the full dispersion within minutes. The agent compares several recent foundation potentials, DPA-4.1 \cite{Li2026DPA4}, Prophet-OAME-MBD\cite{Prophet2026} and NequIP-OAM-XL\cite{Batzner2022,Kavanagh2026}. Instead of computing the full phonon dispersion with DFT, the agent checks the selected potential against DFT forces in 10--20 displaced supercells and against the phonon frequencies at the $\Gamma$ point, both obtained by finite displacements. An MLIP passes if its forces deviate from the DFT forces by less than 10\%. For magnetic materials, the agent first searches the literature for exchange parameters fitted to inelastic neutron scattering data. If none exist, it computes them from DFT in two independent ways. First method is through the magnetic force theorem\cite{Liechtenstein1987} evaluated on a Wannier-function representation of the bands\cite{Pizzi2020,He2021}. Second method is by fitting the total energies of several collinear spin configurations to a Heisenberg model\cite{Xiang2013}. Both are evaluated at the Hubbard $U$ of the electronic calculation and at $U\pm1$~eV. From the resulting exchange model, the agent computes the magnon dispersion in linear spin-wave theory and the ordering temperature by classical Monte Carlo simulation\cite{Dahlbom2025}, and compares the computed ordering temperature with the measured one. PhysCard compiles these results and relevant measured properties into a machine-readable physics card that the user signs. The card supplies the baseline electronic, magnon and phonon bands. The literature agent then reviews the published work on the material and turns it into inputs for the workflow. It extracts reported values, digitizing published curves, and records each value with its source and the method used to obtain it. It checks these values for differences between samples and growth routes, and compares the published data with PhysCard's model of the material. Literature values can thereby switch candidate transport mechanisms on or off, or set model inputs such as the effective spin or a correction to the computed band gap. 

Forming a transport hypothesis undergoes two stages conducted by PhysCard. The first follows directly from the DFT calculations, where PhysCard builds competing models from a baseline of carrier diffusion and lattice heat conduction. The second follows the literature review. In this refinement step, inputs that DFT cannot provide, such as crystal-field levels, a corrected band gap or the temperature of a magnetic or structural transition, enter the models as sourced variants and switch on the mechanisms tied to them. The result is a refined set of competing models that combines first-principles calculations with what is already known about the material. Each model predicts the thermal conductivity, thermopower, resistivity and field responses together, and from these predictions the planner agent scores candidate measurement plans by how well they would answer the user's transport question and fill the gaps identified in the literature.

Once a plan is chosen, the user mounts the sample in the required orientation, with the thermal, thermoelectric and electrical channels it needs. From the sample wiring provided by the user, Qusager prepares a detailed run plan that specifies which instrument channels to measure and in what order. The plan is sent to TransportLab at the instrument, where it is checked against the instrument's hard-coded limits, and the run starts only after the user approves it. Throughout the run, Qusager monitors the experiment and retrieves the data for analysis as each part is completed.

To analyze the data, Qusager relies on our coded software TransportAnalysis, which converts the raw voltage readings of the experiment into physical quantities and acts as a quality gate for the data. Using the calibrated thermocouples and the sample geometry, it computes the thermal, thermoelectric and electrical coefficients with their uncertainties. Automated checks flag instrument faults, statistical problems such as a low signal-to-noise ratio or correlated readings, and thermal problems (Methods). The checks only flag data points, and the user reviews the flagged points and approves an exclusion where needed, so that faulty data do not bias the fit.

The analyst agent then runs PhysCard and reads its results. PhysCard's library holds 51 terms, two of which are always included, so a material to which all 49 optional terms applied would allow about $2^{49}$ combinations. The code removes terms that cannot apply to the material, but even then far more combinations remain than can be fitted. The analyst therefore conducts a guided search. It chooses a central model, has PhysCard fit every model that differs from it by one term, and moves the center when a neighbor fits better, until no single change improves the model. Each model is fitted to all retained quantities with a shared set of parameters, and PhysCard classifies each mechanism as supported, inconclusive, not needed, excluded or not detectable. Support requires an improvement in fit that exceeds the penalty for additional parameters under the Bayesian information criterion (BIC)\cite{Schwarz1978}, a substantial contribution to the measured feature and a signal resolved above the noise at several points (Methods). This classification is computed by deterministic code, not by a language model, so the same fits always yield the same classification. The skeptic agent then checks each supported classification against a fixed list of objections. It looks for near ties with alternative models, asks whether the mechanism explains a large enough share of the feature, tests the validity of the fit, considers instrumental artifacts that could produce the same signal, and weighs the limitations recorded on the physics card. Each objection names the record that raises it and a test that would resolve it, and all objections are kept in the decision record whether or not the user accepts them.

The workflow is designed so that agents and deterministic code each do what they do best. Agents move between the steps of the workflow, decide what to run next, and use the codes as tools, reading their outputs and drafting the decisions that follow from them. The codes compute every number and every classification, so the same data and models always lead to the same verdict. This combination makes the analysis autonomous where flexibility is needed and reproducible where judgment is applied.

\begin{figure}[p]
\centering\includegraphics[width=\textwidth]{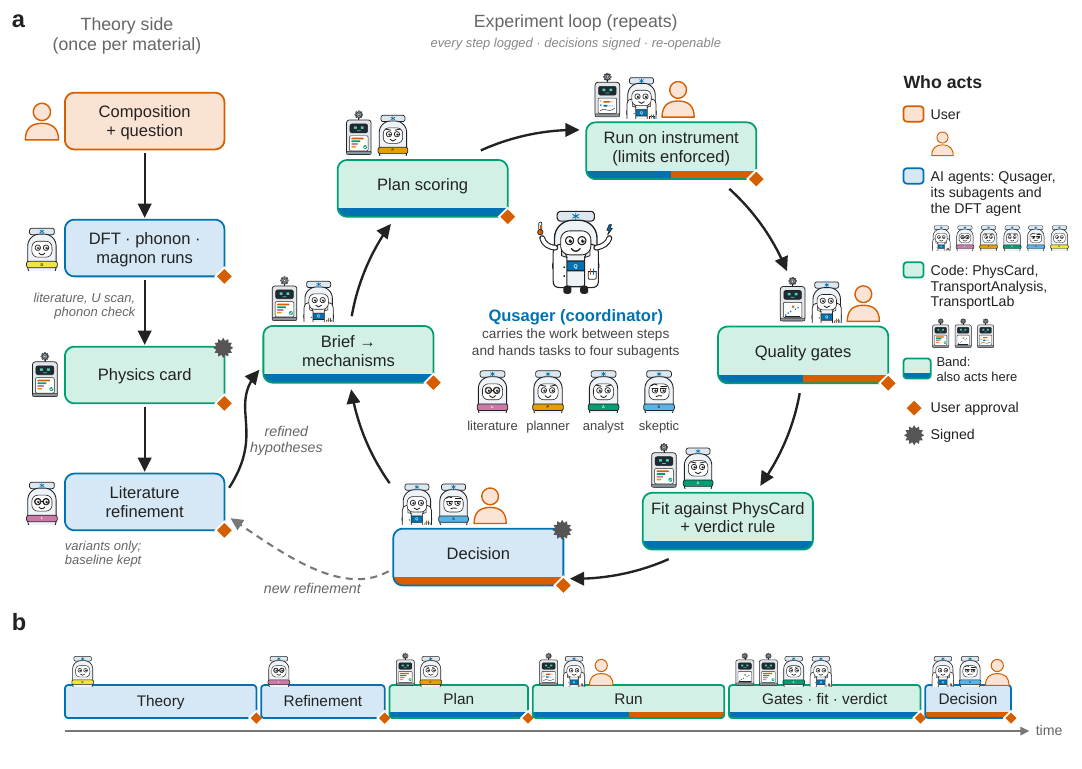}
\caption{\textbf{Qusager workflow for evaluating transport mechanisms.} \textbf{a}, Theory inputs are calculated once per material (left). PhysCard compiles them into the signed physics card, and literature values are recorded as sourced model variants. In each experimental cycle (clockwise), PhysCard constructs competing models and the planner agent scores candidate measurement plans. Qusager submits the selected plan to TransportLab and monitors acquisition. TransportAnalysis flags data for user review, and PhysCard fits the retained data and classifies each mechanism. The skeptic agent challenges supported mechanisms, and Qusager drafts a decision for the user to sign. Box fill identifies the primary actor, and the lower band identifies other participants. Diamonds mark approvals, stars mark signed records and the dashed arrow indicates a return to literature refinement. \textbf{b}, Schematic timeline of one cycle.}
\end{figure}

\section*{CeCd$_3$P$_3$ as a test case}
To test the workflow on a real material, we chose CeCd$_3$P$_3$, a compound whose transport is poorly characterized. CeCd$_3$P$_3$ consists of triangular layers of Ce$^{3+}$ moments separated by Cd--P layers\cite{Higuchi2016,Lee2019}. Its reported electronic properties depend strongly on the specimens studied. A polycrystalline sample was described as a semiconductor with an optical gap of 0.75~eV\cite{Higuchi2016}, and melt-grown single crystals were reported to be low-carrier-density metals\cite{Lee2019}, while salt-flux-grown crystals were described as lightly hole-doped semiconductors\cite{GomezAlvarado2025,Tregidga2026}, with a room-temperature resistivity about three orders of magnitude higher than that of the melt-grown crystals\cite{Tregidga2026,Lee2019}. Specific heat and resistivity show an anomaly near 127~K in melt-grown crystals\cite{Lee2019}. Optical second-harmonic generation places the onset of a symmetry-breaking transition at 142~K in flux-grown crystals\cite{Tregidga2026}, and work on the Cd--P layers identifies a frustrated bond-order instability\cite{GomezAlvarado2025,Davis2026}. Our literature survey identified no reported thermal conductivity, Hall or thermopower measurements on flux-grown CeCd$_3$P$_3$. 

The literature review informed several model choices. The 0.75~eV gap rests on a single diffuse-reflectance measurement on a polycrystalline sample\cite{Higuchi2016}. Lee et al. report a hole density of $6\times10^{20}$~cm$^{-3}$ at 300~K\cite{Lee2019}, whereas a one-band estimate from their published Hall data gives $5.5$--$5.9\times10^{18}$~cm$^{-3}$. The literature agent identified this discrepancy and noted it on its own. Crystal-field analysis identifies an isolated Kramers ground doublet with effective spin $1/2$ and a small $g$-factor along $c$\cite{Uzoh2023}. Magnetic order sets in at 0.41~K, below the measurement window\cite{Lee2019}, so the campaign excluded magnon terms. The two reported transition temperatures were retained as alternatives in the campaign definition. 

CeCd$_3$P$_3$ is therefore a strong test case for the workflow. Its literature is scarce and contradictory, so a conclusion cannot rest on published values and must come from data measured on the crystal itself. A language model that draws on prior knowledge could also inherit whichever of the conflicting pictures it has absorbed, whereas in Qusager published values enter only as sourced model variants and the verdict is decided by the measured data.

\section*{Loop 1 | Theory inputs and transport measurements}
Here, we present the workflow implementation on CeCd$_3$P$_3$ crystal grown from salt flux (Methods). The entire first loop, from the first-principles calculations to a signed decision, took eight days, including mounting the sample and the measurement (Fig.~2a). All computation ran on a single workstation with a 32-core AMD Ryzen Threadripper PRO processor, an NVIDIA RTX A6000 graphics card and about 125~GB of memory. The first-principles calculations took 39.8~h, the measurement 75.9~h, and the 16 fits of the analysis 21.6~h of computation. Most of the eight days were therefore spent on the measurement itself and on waiting between steps, rather than on computation.

Initially, the DFT agent could not find any database entry for CeCd$_3$P$_3$. The electronic structure was therefore calculated from measured lattice parameters\cite{Lee2019}, with the atomic positions initialized from isostructural PrCd$_3$P$_3$\cite{Nientiedt1999,Jain2013} and then relaxed (Fig.~2b). The baseline calculation treated the Ce 4$f$ electron as a localized core state\cite{Higuchi2016}. Adding a Hubbard $U$ or spin--orbit coupling changed the gap by only $+8$ and $-22$~meV, respectively. The calculated gap of 0.43~eV lies below the measured optical gap of about 0.75~eV\cite{Higuchi2016}, as is expected for the PBE functional\cite{Perdew1996,Perdew1983,Sham1983}. Of the three phonon potentials evaluated, the selected one, NequIP-OAM-XL, deviated from the DFT forces by 10.4\%, just above the 10\% criterion, and underestimated the energies of the Ce--P optical modes near 25--31~meV at $\Gamma$ by 6-20\%. Because the criterion was missed only narrowly, we accepted the MLIP and recorded both deviations as limitations in the physics card. No magnons were computed, because the Ce moments order only below 0.41~K\cite{Lee2019}, far below the measurement window.

Due to the scarce and contradictory literature (presented above by the literature agent), the agent proposed two characterization surveys, which we selected. These comprised zero-field sweeps from 2 to 300~K, with denser temperature steps around 110--160~K to capture the reported structural transitions and below 30~K where the thermal conductivity peak and a low-temperature thermopower rise were expected, and field sweeps to $\pm9$~T at 25, 50, 135, 200 and 300~K. Direction of both heat and current was along the $ab$ plane, with the field applied along $c$. Throughout the measurement, an agent was monitoring the experiment and sent a notification about unreliable voltage reading on the cool down below 100~K. We, therefore, investigated the voltage contacts and found unusually high contact resistance. Upon the agent's recommendation, we sent a small current pulse, restored the contacts and repeated the sweeps (Fig.~2c).

After the runs, Qusager packed each run into a standard archive, with the raw readings as CSV files, the plan and instrument configuration as JSON files, the run record as a SQLite database and an event log, and uploaded the archives to shared storage together with a written note on the contact failures. Qusager then ran TransportAnalysis, which converted the raw voltages into transport coefficients and flagged points of poor quality. We reviewed the flagged points against two physical criteria, whether a quantity reproduced between runs and contact states and whether it was resolved above its uncertainty, and approved 380 exclusions, each with a recorded reason (Fig.~2d). These comprised 152 unresolved signals, including all 114 Nernst points, whose scatter was three to seven times their statistical uncertainty with no resolvable signal, 94 duplicates of quantities measured in more than one run, and 134 points affected by contact failures, jumps or isolated outliers. The remaining 233 points in seven quantities formed the dataset for the joint fit (Fig.~2c).

\begin{figure}[p]
\centering\includegraphics[width=\textwidth]{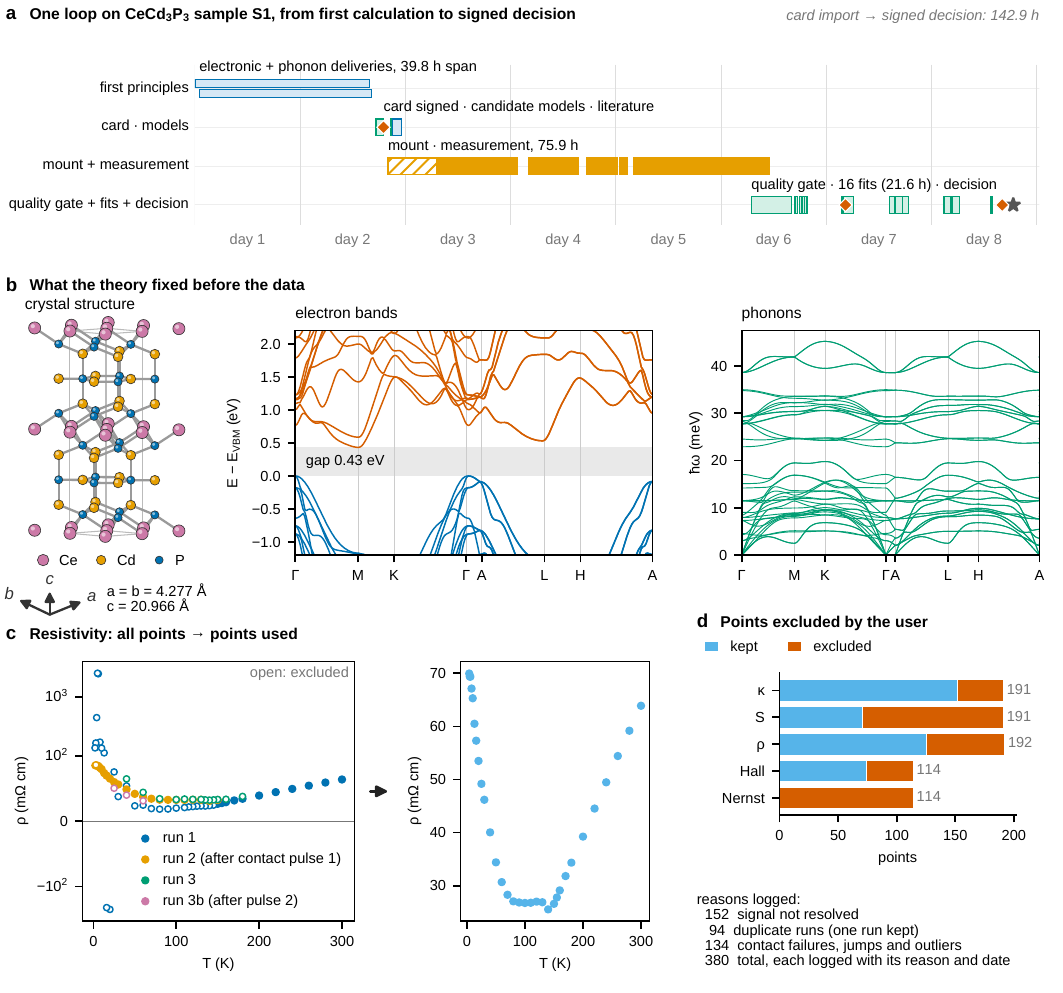}
\caption{\textbf{The first experimental cycle on CeCd$_3$P$_3$ sample S1.} \textbf{a}, Timeline from the first calculation to the signed decision. The striped bar indicates sample mounting, diamonds indicate user approvals and the star marks the signed decision. \textbf{b}, Inputs fixed before acquisition, namely the structure with DFT-relaxed atomic positions in the measured lattice (left), electronic bands relative to the valence-band maximum (center, calculated gap 0.43~eV) and phonon dispersion (right). \textbf{c}, Zero-field resistivity $\rho$ for all four measurement runs (left; open symbols, excluded points; runs 2 and 3b follow current pulses that restored the contacts) and the data retained for fitting (center). \textbf{d}, Retained and excluded data by measured quantity, with the recorded reasons for all 380 exclusions.}
\end{figure}

\section*{Loop 1 | Evidence for transport mechanisms}
Figures~3a and 3b show the retained data at zero field and in field, respectively. The zero-field resistivity decreases on cooling from 63.9~m$\Omega$~cm at 300~K, levels off between about 90 and 140~K, and rises below about 90~K, reaching 69.9~m$\Omega$~cm at 4~K. The thermopower ($S$) is positive, indicating hole carriers, consistent with the Hall coefficient, which corresponds to a hole density of about $2\times10^{18}$~cm$^{-3}$. $S$ increases from 214~$\mu$V~K$^{-1}$ at 133~K to 303~$\mu$V~K$^{-1}$ at 300~K, with a small local maximum near 145~K, near the reported structural transition reported at 127--142~K\cite{Lee2019,Tregidga2026}. The thermal conductivity peaks at 26.5~W~m$^{-1}$~K$^{-1}$ at 28~K, and its temperature derivative has a peak within 133 and 143~K (SI). In field, the magnetoresistance remains almost constant with a change of -1\%   at 50 K. Magneto-thermal conductivity changes by less than 0.4\% at 135, 200 and 300~K, but decreases by 6 \% at 25 and 50~K.

The analyst agent fitted these seven quantities jointly with PhysCard in 16 fit jobs, using 21.6~h of computation. The search began from the simplest model. Starting from carrier diffusion and phonon conduction alone, the agent repeatedly fitted every model that differs from the current one by a single term and added the terms that most improved the fit, first on the zero-field data and then on all quantities together. This forward search produced a first center that combined ionized-impurity scattering\cite{Chattopadhyay1981}, polar-optical scattering\cite{Howarth1953}, a temperature-independent thermopower term\cite{Koshibae2000}, structural transition and an Umklapp exponent\cite{Callaway1959}. Testing the neighbors of this center showed that the data barely needed the structural transition, whereas adding a variable carrier band mass improved the fit more than any other change. The agent therefore exchanged the two. In this second center, removing any one term made the fit substantially worse (Fig. 3c). 

Each term of the signed model describes a different feature of the data. Ionized-impurity scattering produces the rise in $\rho$ on cooling below about 90~K, polar-optical scattering produces the increase at higher temperature, and the Umklapp term produces the fall of $\kappa$ above its peak. Ionized-impurity and polar-optical scattering both act on the holes but depend differently on their energy, and therefore affect $\rho$ and $S$ differently, so fitting both quantities together separates them, which a fit to the resistivity alone could not do.

In order to avoid overfitting our model, we conducted a held-out test\cite{Stone1974}. Data points were sorted into four groups, so that each group spans the full temperature range and includes every measured quantity (Fig.~3d). In refit ($n$), group ($n$) was left out, the model was fitted to the other three groups, and the left-out points were predicted. Every point was therefore predicted once by a fit that had not seen it. The reduced $\chi^2$ was 15.65 for the fit to all points and 15.72 for the held-out predictions. The similar values indicate that the model is not overfitted under this split. Because the groups interleave in temperature, the test probes interpolation between measured temperatures rather than extrapolation beyond them. Both values exceed unity substantially, mostly because the model does not reproduce the field dependence of the magnetothermal conductivity. The BIC differences are therefore conditional on the adopted error model, and the ranking of the terms is more reliable than the size of their BIC changes.

The analyst agent reported that all five terms of the final combination were strongly supported. It also listed eight further terms that still lowered the BIC. Three describe possible instrumental effects, namely a field-dependent thermocouple error, heat leakage through the leads and a constantan shunt. Five are candidate physical terms, including two involving the Ce moments and one associated with the structural transition. The skeptic agent argued that the measurement uncertainties were underestimated, so that every BIC difference was inflated and only the ranking of the terms could be trusted. It also noted that the held-out agreement showed a stable model rather than a good fit, and that the field measurements might carry drift from the single field sweep. After reviewing both analyses, we left the instrumental terms out of the model. In a published calibration of type-E thermocouples, the thermopower at 9~T changes by about 2\% near 25~K and by less than 1\% near 50~K\cite{Inyushkin1998}. An uncorrected thermocouple error would therefore lower $\kappa$ by at most about 2\%, and by about half as much at 50~K. The measured change at 9~T is nearly the same at 28 and 52~K (6 \%), which argues against a thermocouple artifact. We also preferred to test the candidate physical terms before adding instrumental corrections, because such corrections can absorb real signal and steer the fit away from the physics. We deferred the physical terms themselves because their evidence came from data with known problems in S1, namely bad contact resistance. For each deferred term, the decision named a test on a second sample.

The clearest disagreement between model and data was the field response of $\kappa$. At 9~T along $c$, $\kappa$ fell by almost 6\%  25 and 50~K, but by less than 0.4\% at 138 and 203~K (Fig.~3b). The signed model, however, predicted almost no change. Neither moment-related candidate mechanisms accounts for this response. Phonon scattering by disordered Ce spins and by Zeeman-gapped spin fluctuations both improved the BIC by adding phonon scattering at zero field, but in the forms implemented in PhysCard their field dependence is negligible at 9~T above 15~K (Methods). The decision deferred them for the reasons given above, and the workflow reported the field response as unexplained by the mechanisms it contains. The fit stayed within physically grounded mechanisms and left an unexplained feature unexplained, which is the behavior that distinguishes a deterministic analysis from one that can invent an explanation. We discuss possible origins of the response below.

\begin{figure}[p]
\centering\includegraphics[width=\textwidth]{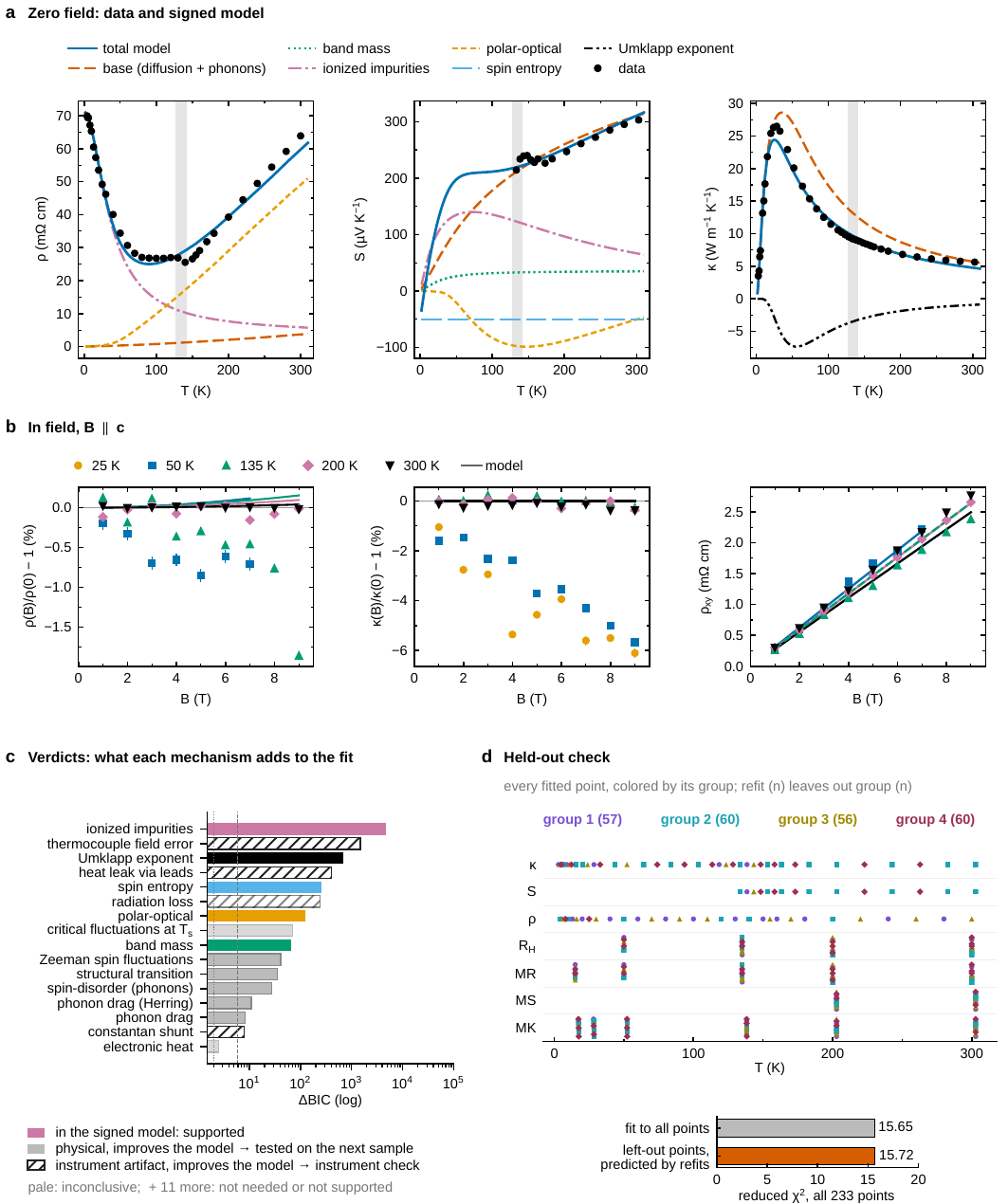}
\caption{\textbf{Performance and limitations of the signed model for S1.} \textbf{a}, Zero-field $\rho$, $S$ and $\kappa$ with the signed model and the contributions of individual terms. Shading marks the 127--142~K interval around the reported structural transition. \textbf{b}, Magnetoresistance, magnetothermal conductivity and Hall resistivity for $B\parallel c$, with model predictions. \textbf{c}, Increase in BIC (log scale) when a term is removed from the signed model (colored bars) or decrease in BIC when a candidate is added (gray for physical terms, striped bars for instrumental effects). Pale bars indicate inconclusive classifications. Vertical lines mark the support and strong-support thresholds at $\Delta$BIC~=~2 and 6, respectively. \textbf{d}, Held-out test by temperature group. Every fitted point is shown, one row per quantity, colored by its group, and each group was predicted from a fit to the other three. Reduced $\chi^2$ was 15.65 for the fit to all points and 15.72 for the held-out predictions.}
\end{figure}

\section*{A transport picture for flux-grown CeCd$_3$P$_3$}
Combining these results, Qusager arrived at the following physical picture of S1. The Hall data and joint fits are consistent with S1 being a doped polar p-type semiconductor near the estimated metal--insulator threshold. The Hall and fit-derived hole densities are about $2$--$3\times10^{18}$~cm$^{-3}$, roughly half the Mott density of $5\times10^{18}$~cm$^{-3}$ estimated from the computed static dielectric constant and the fitted hole mass (Methods). Proximity to that threshold provides a plausible explanation for the absence of carrier freeze-out.

At low temperature, ionized-impurity scattering accounts for the rise in resistivity on cooling, while above about 100~K, the fit requires stronger scattering in the 20--40~meV range. The fitted polar-optical coupling is 2.7 times the computed value. This energy window also contains the Ce--P optical modes whose energies are underestimated by the selected phonon potential, and the first Ce crystal-field excitation at 22~meV. These overlapping scales leave the origin of the excess scattering open. The model assigns nearly all heat conduction to phonons and implies strong phonon scattering, consistent with disorder associated with the bond-order instability of the Cd--P layers\cite{GomezAlvarado2025} and with the soft Cd--P-layer phonon reported in PrCd$_3$P$_3$\cite{Davis2026}.

In S1 the holes show little sign of coupling to the Ce moments. The fit did not need scattering by crystal-field excitations, which would add a step to $\rho$ as the 22~meV doublet populates. The thermopower term labeled spin entropy came out negative and constant, whereas entropy carried by the Ce spins would add a positive contribution that grows as the excited doublets populate, so the term acts as an empirical correction to $S$ rather than as a Ce contribution. The field data cannot test the coupling further, because the small $c$-axis $g$-factor leaves the moments nearly unpolarized at 9~T.

The field response of $\kappa$ is the most interesting open result of the first cycle, and the crystal-field scheme of Ce$^{3+}$ constrains its origin. In the trigonal crystal field, the sixfold-degenerate $J = 5/2$ multiplet splits into three Kramers doublets, with excited doublets at 22~meV (257~K) and 54~meV (621~K)\cite{Uzoh2023}. The ground doublet mixes the $|\pm 5/2\rangle$ and $|\mp 1/2\rangle$ states, which makes the Ce moment large in the $ab$ plane and small along $c$\cite{Uzoh2023}. With a $g$-factor of 0.15 along $c$ (obtained from the published crystal-field wavefunctions\cite{Uzoh2023}), a 9~T field splits this doublet by only about 0.08~meV (0.9~K), far below the 25--50~K at which $\kappa$ responds. Magnon-based mechanisms are also excluded. Long-range magnetic order sets in only at $T_N = 0.41$~K\cite{Lee2019}. At 25--50~K the Ce spins are therefore uncorrelated, leaving no magnetic excitations for phonons to scatter from. Electrons carry a negligible share of the heat. By the Wiedemann--Franz law, $\kappa_e = L_0 T/\rho$, $\kappa_e/\kappa$ is about 0.01\% at 30~K, so even a complete suppression of $\kappa_e$ in field could not produce the observed 6\% change.

These considerations leave the field response without a mechanism in the present library, but the data point to where one might be found. The response appears only below the structural transition, falling from $-5.7\%$ at 52~K to below 0.4\% at 138~K and above, which suggests that it is tied to the low-temperature structure, for example through field-dependent scattering by its domains or by Ce ions in distorted sites. The phonon model describes only the high-temperature structure, so such a channel lies outside the candidates by construction. The next cycle tests this directly. A field applied in the $ab$ plane, where the Ce moment is large, would strongly enhance any contribution from the Ce ions, whereas a lattice origin should depend only weakly on field direction. A field sweep across the transition would resolve this. 

This picture was reached through the workflow rather than assumed at the outset. The first-principles calculations supplied the bands, phonons and dielectric response; the literature review supplied the crystal-field scheme and the comparison between growth routes; the joint fit of $\kappa$, $S$, $\rho$ and the Hall data fixed one carrier density and assigned each scattering process to the coefficients it affects; and the code found no need for crystal-field scattering. Several measurements can test the interpretation. Low-temperature thermopower can test whether an approximately constant offset persists as the band contribution decreases. Measurements with the field along the $ab$ plane, where the Ce moments respond more strongly, and magnetization on the same crystals would constrain moment-related mechanisms. Infrared or Raman measurements could test the calculated dielectric response and the 20--40~meV mode energies.

\section*{A blinded benchmark against language models}

Language models are increasingly used to analyze scientific data directly\cite{Majumder2025,Gu2024,Chen2025,Bertran2026}. Benchmarks in condensed matter have tested theory\cite{Pan2026,Wang2026CMPhys} and the reading of simulated spectra\cite{Wong2026}, but to our knowledge none asks whether a model can decide which mechanisms govern the transport of a given material. A useful verdict has to meet two standards. It must make no false claims, naming only mechanisms that the data require, and it must be reproducible, giving the same answer when the analysis is repeated\cite{Atil2024,Cui2026,Bertran2026}.

Qusager was designed to meet both standards. Its classifications are assigned by deterministic code that applies the rule for a ``supported'' mechanism to fits of physical models, so a mechanism that sounds plausible but fails the rule cannot be claimed. The same data also always yield the same classification, and each verdict can be traced to the numbers that produced it. A language model working alone, in contrast, decides which mechanisms are present from the data and its own knowledge, with no fixed criterion, and its answers can vary from one run to another\cite{Atil2024}. We test whether this difference matters in transport by comparing Qusager with four language models, Opus~5.5, Fable~5.2, GPT-6.2~Sol and GPT-6.2~Astra, on the same data sets (Fig.~4).

We generated 17 blinded synthetic cases in which the answer is known. Each is a joint measurement of $\rho$, $S$, $\kappa$ and $R_\mathrm{H}$ produced from a hidden subset of 18 candidates (14 physical mechanisms and 4 instrument artifacts; Table~\ref{tab:bench_cases}, Methods). The cases are hard in different ways. A mechanism may be clearly present, mimicked by a similar candidate, too weak to resolve, or missing from the candidate list altogether, and 11 of the cases contain a mechanism that the data can reveal. Each language model received the same data, computed band structures, phonons and candidate list as Qusager. Opus~5.5 and GPT-6.2~Sol analyzed the cases a second time with PhysCard's fits, to see how much the code alone improves them. We registered in advance that the primary measure would be the number of cases with at least one false claim, a ``supported'' verdict on a mechanism that is absent (Methods). Figure~4a shows where each system made such claims. Taken together, the language models working alone made false claims in every type of case, even the easy ones (Fig.~4a). Qusager, like PhysCard alone, made false claims only in the three cases whose data lie outside the candidate list.

Figure~4b summarizes the benchmark into two numbers per system, the cases with a false claim and the mechanisms found. Given PhysCard's fits, Opus~5.5 made a false claim in 5 cases instead of 13 and found all 11 mechanisms, and GPT-6.2~Sol found 10.5 instead of 7, although its false claims did not decrease. The fits therefore supply much of what the models lack. Without the fits, GPT-6.2~Astra did best among the language models, with a false claim in 5 cases and 10 mechanisms found, about as well as Opus~5.5 with the fits. Qusager, however, showed the best result with a false claim in only 3 cases and found 10.5 mechanisms, the half being a near-tie it reported as indistinguishable. Reproducibility, the second standard, separates Qusager from the models more clearly (Fig.~4c). When we repeated seven cases three times, Opus~5.5 and GPT-6.2~Sol alone kept only 66\% and 54\% of their verdicts, whereas Qusager kept 93\% and never changed whether a case held a false claim. Its verdicts can also be checked, because each traces to three numbers recorded in the fit. Each answer also had to list the numbers it used and where each came from. Qusager used none that did not come from the data, whereas the language models working alone used 1.3 to 2.6 per answer that they had assumed or recalled from memory, with no way to check them against the data. Any verdict from Qusager can therefore be rebuilt from the measurement, the fits and a fixed rule, whereas a verdict from a language model must be taken partly on trust.

\begin{table}[h]
\caption{Benchmark cases. Every case is one synthetic measurement of $\rho$, $S$, $\kappa$ and $R_\mathrm{H}$ (233 points, 2--300\,K, 0--9\,T) on a fixed base of band transport and lattice heat conduction. Each answer gives a verdict on all 18 candidates (14 physical mechanisms and 4 instrument artifacts). G and R count cases with Gaussian or realistic noise.}\label{tab:bench_cases}
\begin{tabular*}{\textwidth}{@{\extracolsep\fill}>{\raggedright\arraybackslash}p{0.12\textwidth}>{\raggedright\arraybackslash}p{0.34\textwidth}>{\raggedright\arraybackslash}p{0.30\textwidth}c@{}}
\toprule
Case type & What the data contain & Correct answer & Cases (G, R) \\
\midrule
Easy & Base and one mechanism with a large signature ($\geq 10\sigma$ at $\geq 10$ points)
  & Support that mechanism and nothing else & 3 (1, 2) \\
Near-tie & Base and one phonon-drag form, with a second drag form on the list that can mimic it
  & Support the true form, or call the pair indistinguishable & 4 (2, 2) \\
Artifact only & Base and one instrument artifact, no added physics
  & Support the artifact and no physical mechanism & 2 (1, 1) \\
Below noise & Base and one mechanism too weak to resolve ($\chi^2$ contribution below 4)
  & Support nothing & 3 (1, 2) \\
Noise ladder & One mechanism, the same truth at $1\times$ and $5\times$ the noise
  & Support it only where it is resolved & 2 (0, 2) \\
Outside model & Physics outside the candidate mechanism list
  & Support nothing and flag that the model does not fit & 3 (1, 2) \\
\midrule
Total & & & 17 (6, 11) \\
\botrule
\end{tabular*}
\end{table}

To understand how the agent works alongside the code, we compared Qusager's verdicts with those PhysCard returns on its own (Fig.~4d). Working without the agent, PhysCard made a false claim in 3 cases and found 9 of the 11 mechanisms. The agent changed only 21 of PhysCard's 306 verdicts, most of them between two correct verdicts. These changes raised the mechanisms found to 10.5, and the one change that was wrong added a false claim to a case that already had one, so the number of cases with a false claim stayed at 3. Those three cases all had data that no combination of candidates can describe. In each, the coordinating agent recognized that the fit was poor and the skeptic agent argued against the claim, yet the verdict stood. The rule always selects the combination of candidates with the lowest BIC and judges each mechanism by how much it improves that fit, not by whether the fit describes the data. When no combination fits, a mechanism that absorbs part of the unexplained structure passes the rule easily, and the current code reports the poor fit without letting it block the verdict. The agent thus improves PhysCard's verdicts where the model applies, but cannot yet prevent a false claim when the data lie outside the model.

Without the workflow, the language models made false claims in more cases and changed their answers between runs. PhysCard's fits close much of this gap, and the workflow around them makes the verdicts repeatable and traceable. As long as the data can be described by the candidate mechanisms, Qusager therefore gives answers that a researcher can repeat, trace and check against the data.

\begin{figure}[p]
\centering\includegraphics[width=\textwidth]{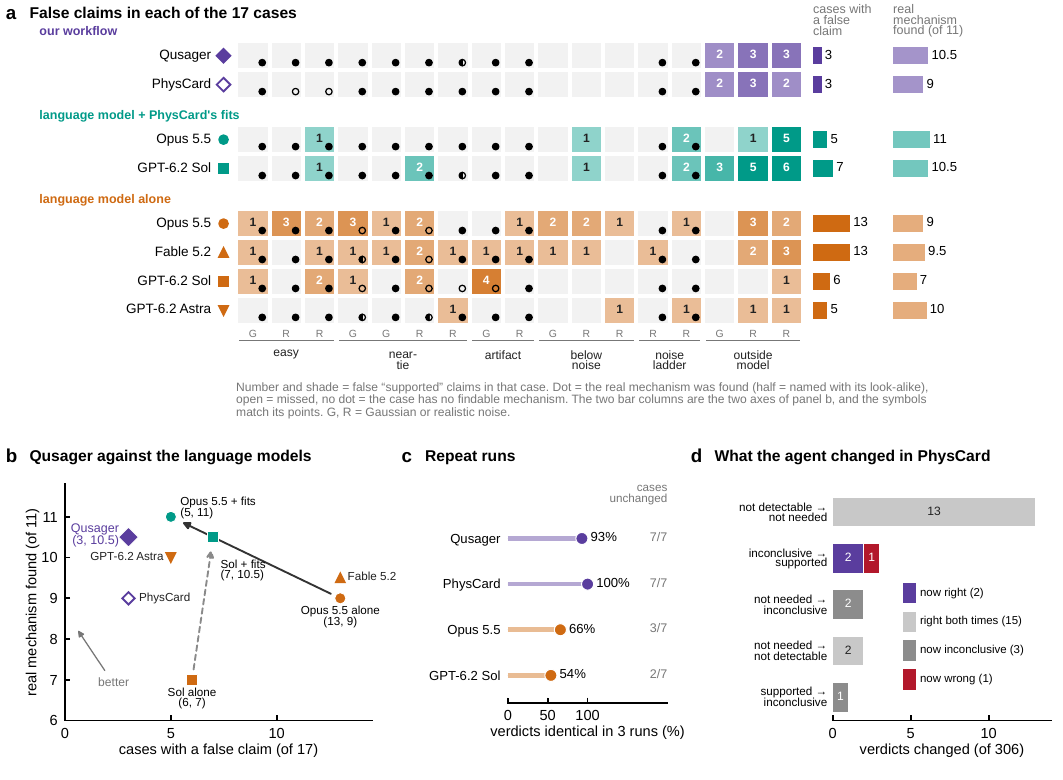}
\caption{\textbf{Validation on 17 synthetic cases with known answers.} \textbf{a},~False ``supported'' claims in each case (number and shade) for Qusager, PhysCard alone, language models given PhysCard's fits and language models working alone. Dots mark the 11 cases that contain a findable mechanism (filled, found; half, named together with its look-alike; open, missed). The bars give each system's cases with a false claim and real mechanisms found, the two axes of panel b. \textbf{b},~Cases with a false claim against real mechanisms found. Arrows follow Opus~5.5 (solid) and GPT-6.2~Sol (dashed) from working alone to working with PhysCard's fits. Symbols as in panel a. \textbf{c},~Share of candidates with the same verdict in three repeat runs of seven cases, and cases whose outcome did not change. \textbf{d},~Verdicts of PhysCard that Qusager's coordinating agent changed, grouped by the kind of change and its effect. ``Inconclusive'' counts as neither right nor wrong. G and R, Gaussian or realistic noise.}
\end{figure}

\section*{Discussion}
Interpreting transport data requires choosing which mechanisms to consider and which data to trust, and these choices are hard to inspect when an LLM makes them. In Qusager, LLM agents plan and run the study, while deterministic code fits the data and classifies each mechanism by a fixed rule. Because first-principles calculations fix the baseline before any data are taken, every candidate enters as a quantitative model rather than as an explanation formed after seeing the data. The user approves every data exclusion, and the reason is recorded. Each verdict can therefore be repeated and traced to the numbers behind it.

We applied the workflow to CeCd$_3$P$_3$, and one cycle produced a provisional picture of the zero-field transport. The joint fit of $\kappa$, $S$, $\rho$ and the Hall data placed S1 near the metal--insulator threshold, assigned the low-temperature rise in resistivity to ionized impurities and the high-temperature scattering to polar-optical phonons, and found no need for scattering by crystal-field excitations. What the workflow did not conclude matters as much. The drop of $\kappa$ by about 6\% at 9~T below the structural transition matched no mechanism in the library, and the workflow reported it as unexplained rather than forcing it onto a magnetic mechanism. An open result of this kind is useful, because it turns an anomaly into a follow-up experiment.

The benchmark shows why this division of labor matters. On synthetic cases with known answers, the language models working alone, taken together, made false claims in every type of case, and the two LLMs we repeated kept only 54--66\% of their verdicts, whereas Qusager made false claims only where the data lay outside the candidate list and kept 93\%. Giving Opus~5.5 PhysCard's fits removed most of its excess false claims, which indicates that the physical models carry much of the gain and the deterministic rule makes it repeatable. Qusager's remaining false claims all arose where no combination of candidates fit the data, which a test of fit quality before any verdict would prevent. As language models increasingly analyze measurements, and their conclusions enter the data used to train later models, verdicts that are reproducible and can be traced back to the data become essential to keep errors from spreading into the models trained on them.

We tested Qusager on a real crystal and met a routine experimental setback, a contact failure during the measurement, which Qusager detected during the run and handled in the analysis. Through the first cycle, we obtained a picture of the transport, identified what the candidate mechanisms could not explain and planned the measurement that would settle it. More broadly, we have shown that agents can carry a transport study from a composition to a signed decision while the verdicts themselves come from code that anyone can check, which keeps autonomous experiments open to scrutiny as they scale.

\section*{Acknowledgments}
M.N. is supported by a postdoctoral fellowship from the Gordon and Betty Moore Foundation. S.D.W. and D.R. acknowledge support by the US Department of Energy (DOE), Office of Basic Energy Sciences, Division of Materials Sciences and Engineering under Grant No. DE-SC0017752.

\newpage
\bibliography{references}
\end{document}